\documentclass[sigconf,nonacm,screen]{acmart}

\usepackage{algorithm}
\usepackage{algpseudocode}
\usepackage{multirow}
\AtBeginDocument{%
  }

\setcopyright{none}
\copyrightyear{}
\acmYear{2026}
\acmDOI{}
\acmISBN{}

\begin{document}

\title{Inlining MLIR with Machine Learning Guided Optimization}

\author{Andrew Kallai}
\email{andrewka@udel.edu}
\orcid{0009-0001-2519-0133}
\affiliation{%
  \institution{University of Delaware}
  \city{Newark}
  \state{Delaware}
  \country{USA}
}

\author{Sunita Chandrasekaran}
\email{schandra@udel.edu}
\orcid{0000-0002-3560-9428}
\affiliation{%
  \institution{University of Delaware}
  \city{Newark}
  \state{Delaware}
  \country{USA}
}

\begin{abstract}
Compiler optimization involves selecting transformations under competing objectives, including execution performance, code size, and compilation cost. Because evaluating all possible optimization decisions and transformation sequences is generally impractical, compilers rely on heuristics and cost models to estimate the profitability of individual transformations. Traditional LLVM Intermediate Representation (IR) optimization passes rely largely on manually designed heuristics, which can perform well across common workloads but may not generalize effectively across structurally unique codes.

This work investigates the use of reinforcement learning (RL) with a combination of imitation learning (IL) within an extension of the LLVM Machine Learning Guided Optimization (MLGO) framework to learn inlining policies directly from Multi-Level IR (MLIR). Specifically, the proposed approach applies learned inlining decisions to the LLVM dialect of MLIR, which can be generated by lowering C/C++ programs through ClangIR (CIR). In the context of RL, inlining is formulated as an iterative decision-making problem in which an agent observes IR-derived program features and selects whether to inline individual call sites. An RL policy is trained offline using compilation-derived optimization feedback; the resulting policy is then deployed during ClangIR compilation.

Evaluation across C/C++ program corpora examines optimization effectiveness, generalization to unseen programs, and the stability of RL policy learning. Additionally, a comparative experiment applies a learned inlining policy at the LLVM IR stage to investigate the relative effectiveness of learned inlining decisions made by the existing MLGO framework. Overall, this work enforces the potential of reinforcement learning to improve compiler MLIR inlining decisions when optimizing for binary size reduction.
\end{abstract}

\ccsdesc[500]{Software and its engineering~Compilers}
\ccsdesc[500]{Computing methodologies~Reinforcement learning}
\keywords{Compiler, Optimization, Inlining, RL, PPO, MLIR, LLVM, ClangIR}

\maketitle

\section{Introduction}

Compiler optimization relies heavily on hand-designed heuristics to make decisions that balance competing objectives, such as execution speed, code size, and compilation time. Although these heuristics have proven effective in practice, they are often based on manually selected features and thresholds that may not generalize well across different programs and compilation environments. Machine learning offers an alternative by learning optimization policies from data, potentially identifying relationships between program characteristics and optimization outcomes that are difficult to capture through manually constructed rules. Previous work has explored replacing traditional compiler heuristics with learned policies, demonstrating that machine learning can be applied to complex compiler optimization problems, including register allocation and function inlining \cite{Trofin2021}.

Function inlining is a compiler optimization in which a function call is replaced with the body of the called function. Inlining is commonly associated with runtime performance improvements because it eliminates function call overhead and exposes additional optimization opportunities. However, inlining can also reduce generated code size. When a function is inlined, the compiler gains access to the surrounding calling site context, allowing subsequent optimization passes to perform transformations such as constant propagation, control-flow simplification, and dead-code elimination. These optimizations may eliminate redundant instructions or even make the original function definition unnecessary. Consequently, although inlining can increase code size by duplicating function bodies, the optimizations enabled by inlining can sometimes produce a smaller final program. Determining when to inline is therefore a nontrivial decision that depends on both the characteristics of the call site and the optimization opportunities exposed by the transformation.

Prior work has investigated function inlining specifically as a code-size optimization problem \cite{10.1145/3475061.3475081}. Research has demonstrated that carefully selecting inlining decisions can improve code size, or binary size, beyond decisions made by conventional compiler heuristics. More recently, machine learning guided compiler optimization in LLVM has involved training learned policies to make inlining decisions automatically. The MLGO framework introduced an approach for separating policy training from compiler deployment, allowing policies to be trained using large program corpora and subsequently embedded into the compiler for inference \cite{Trofin2021}. This separation makes it possible to perform computationally expensive training offline while keeping the compiler's decision-making process efficient during normal compilation.

In this work, we investigate machine learning guided function inlining for binary size reduction in an MLIR-based compilation pipeline. Specifically, we target the MLIR inliner operating on MLIR modules generated through ClangIR, an MLIR-based intermediate representation or dialect for the LLVM Clang compiler. This differs from approaches that operate directly on LLVM IR: our goal is to apply learned inlining policies within the MLIR compilation infrastructure, before lowering the program further through the LLVM compilation pipeline. We use the MLGO repository as the basis for adopting its training infrastructure and learning methodologies, adapting them to the MLIR inlining problem.

We investigate two complementary approaches for training the inlining policy: Proximal Policy Optimization (PPO) and imitation learning. PPO is a reinforcement learning algorithm that updates a policy using reward feedback from the optimization process. In our setting, the policy learns to make inlining decisions based on the resulting binary size objective. Unlike reinforcement learning, imitation learning trains a policy in a supervised fashion using demonstrations generated by existing policies. Specifically, we investigate the BC-MAX algorithm (behavior cloning with maximum-reward baseline selection), an offline imitation-learning approach that uses trajectories collected from multiple baseline policies \cite{marinov2024}. For each program, BC-MAX selects the trajectory that achieves the highest cumulative reward among the available baseline policies and trains a new policy to imitate its inlining decisions. In the context of code-size optimization, this amounts to learning from the decisions of the baseline policy that produces the smallest compiled program. Its iterative formulation can incorporate previously learned policies into the set of baselines, allowing subsequent iterations to improve upon the decisions made by earlier policies. Rather than learning directly through reinforcement-learning updates, BC-MAX constructs supervised learning problems from optimization trajectories.

Using both PPO and BC-MAX allows us to investigate different ways of learning inlining decisions. PPO learns through reward-driven policy updates, whereas BC-MAX learns from the demonstrated decisions of multiple baseline policies. Comparing these approaches can help determine whether an offline imitation-learning method can achieve competitive code-size reductions while reducing the reliance on reinforcement learning interactions. Both approaches are adapted to the MLIR inlining environment using the training utilities provided by the MLGO repository.

We use binary size as the optimization objective because it provides a more deterministic and reproducible measurement than binary execution time. Runtime measurements can be affected by system load, hardware variation, and other sources of measurement noise, making it more difficult to isolate the effects of individual inlining decisions. In contrast, the size of the generated machine code can be measured consistently across repeated compilations under the same configuration. In this work, we evaluate generated code size using the \texttt{.text} section of the resulting object files. This metric allows us to compare the code-generation effects of the learned policies against the default MLIR inliner.

The primary objective of this work is to evaluate whether machine-learning-guided inlining can reduce generated code size compared with the default MLIR inlining heuristic. We compare policies trained using PPO and BC-MAX under the same compilation and evaluation conditions, examining their effects on the resulting binary size across a corpus of ClangIR-derived MLIR modules. Through this evaluation, we investigate the applicability of MLGO training methodologies to MLIR and assess the relative effectiveness of reinforcement learning and offline imitation learning for compiler inlining.

Three key contributions are made through this work:
\begin{itemize}
    \item An \texttt{mlir-opt} optimizer capable of using the MLGO framework for machine-learning-guided inlining optimization.

    \item A large corpus of LLVM IR and ClangIR sourced from the Fuchsia, Chromium, and LLVM projects.

    \item Two serialized TensorFlow Lite (LiteRT) models trained using Proximal Policy Optimization (PPO) reinforcement learning and behavioral-cloning imitation learning, respectively.
\end{itemize}

\section{Related Work}

\subsection{Function Inlining for Code-Size Optimization}

Damásio et al. investigate function inlining specifically as a code-size optimization and propose two approaches: inlining functions that have a single call site, followed by eliminating the original function, and identifying call sites where inlining enables context-sensitive optimizations. Their implementation in LLVM achieves an average code-size reduction of 2.96\%, with reductions of up to 11\% on the MiBench benchmark suite compared with Clang's \texttt{-Os} optimization level \cite{10.1145/3475061.3475081}. Their findings demonstrate that inlining can expose optimization opportunities that outweigh the cost of duplicating function bodies.

Theodoridis et al. further investigate the quality of inlining decisions by studying optimal function inlining. They formulate an approach that substantially reduces the search space of possible inlining decisions, making it feasible to exhaustively evaluate decisions across a large collection of programs from SPEC CPU2017. Their analysis identifies a gap between LLVM's existing inlining strategy and the optimal decisions for binary-size reduction. Based on these observations, they develop an autotuning strategy that improves code size by an average of 7\%, and by up to 28\%, on SPEC CPU2017 compared with the state-of-the-art strategy evaluated in their work. They also report improvements on the LLVM and SQLite codebases \cite{10.1145/3503222.3507744}. This work highlights the potential benefit of exploring inlining decisions beyond conventional compiler heuristics.

Trofin et al. introduce MLGO, a framework for integrating learned optimization policies into LLVM. As a case study, they replace the heuristic-based inlining-for-size policy with learned models trained using policy-gradient reinforcement learning and Evolution Strategies. Their results demonstrate code-size reductions of up to 7\% compared with LLVM's \texttt{-Oz} optimization. Importantly, MLGO separates the policy-training process from compiler deployment: models are trained using program corpora and subsequently integrated into LLVM for inference during compilation \cite{Trofin2021}.

Subsequent work has extended ML-guided inlining to objectives beyond code size. Ashouri et al. introduce MLGOPerf, an end-to-end framework that uses LLVM's ML inliner to optimize runtime performance. Their approach employs an additional machine-learning model to predict the speedup resulting from an inlining decision and uses these predictions to generate rewards for training the inlining policy. This allows the ML-guided inliner to target performance rather than the code-size objective of the original MLGO work \cite{9933151}.

Marinov et al. investigate an alternative to conventional reinforcement learning training in Offline Imitation Learning from Multiple Baselines with Applications to Compiler Optimization. They introduce BC-Max, a behavior-cloning algorithm that learns from trajectories generated by multiple baseline policies. For each program context, the algorithm selects the trajectory with the highest cumulative reward and trains a policy to imitate the selected inlining decisions. The authors apply this approach to compiler inlining for binary-size reduction, iteratively incorporating previously learned policies into the collection of baselines. This work demonstrates the use of offline imitation learning as an alternative to reward-driven policy optimization for code-size-directed inlining \cite{marinov2024}.

\subsection{Learning-Based Compiler Optimization}

Beyond function inlining, reinforcement learning has been applied to several compiler optimization problems, including optimization-pass selection, loop transformations, and high-level synthesis. These studies explore different approaches to representing compiler optimization problems as sequential decision-making tasks.

Wang et al. introduce SuperSonic, a framework that automates the design and configuration of reinforcement learning architectures for compiler optimization. Rather than requiring compiler developers to manually select the learning architecture and its associated components, SuperSonic uses deep reinforcement learning and multi-task learning to identify suitable configurations from training benchmarks. The framework is evaluated on multiple code-optimization problems and demonstrates improvements over hand-tuned methods and other autotuning approaches \cite{10.1145/3497776.3517769}.

Brauckmann et al. introduce PolyGym, an environment for applying reinforcement learning to polyhedral loop optimization. They formulate the space of legal loop schedules as a Markov decision process with a shape-independent representation, providing an environment in which learned policies can explore transformations across different loop programs \cite{9563041}. Similarly, Lamouri et al. introduce Pearl, a deep reinforcement-learning framework integrated with the Tiramisu compiler. Pearl learns to select and apply polyhedral optimizations to general loop nests, using program representations and training techniques intended to improve generalization to previously unseen programs \cite{10.1145/3721145.3725766}.

Other studies investigate learned compiler optimization in specialized compilation domains. Shahzad et al. examine reinforcement-learning strategies for selecting LLVM optimization-pass sequences in high-level synthesis, targeting the generation of efficient hardware implementations \cite{10027131}. Quetschlich et al. apply reinforcement learning to quantum compilation, modeling the compilation process as a sequence of optimization decisions and learning compilation flows that improve expected circuit fidelity \cite{10248002}. Li et al. explore compiler optimization-pass selection using knowledge-guided deep reinforcement learning and graph neural networks. Their approach combines program-structure information with prior knowledge about optimization passes to guide policy decisions \cite{10.1145/3727648.3727682}.

Additional work provides broader methodological context for reinforcement learning. Agarwal et al. introduce reincarnating reinforcement learning, which studies how previously acquired policies and computational work can be reused to accelerate the development of subsequent reinforcement-learning agents \cite{NEURIPS2022_ba1c5356}. Zhu et al. introduce NeuroPlan, which applies deep reinforcement learning and graph neural networks to network-planning decisions rather than compiler optimization \cite{10.1145/3452296.3472902}. Although these works address different application domains, they illustrate broader strategies for reusing prior knowledge and representing structured decision-making problems.

\subsection{Large Language Models for Compiler Optimization}

Large language models have increasingly been investigated as another approach to compiler optimization. Cummins et al. introduce LLM Compiler, a collection of pretrained language models designed for compiler-related tasks. The models are trained on a large corpus of LLVM intermediate representation and assembly code and are fine-tuned to understand compiler behavior and optimization patterns. The authors also investigate specialized models for code-size optimization and assembly-to-IR translation, demonstrating that pretrained language models can be adapted to compiler optimization tasks \cite{10.1145/3708493.3712691}.

The availability of large intermediate-representation datasets has helped support this direction of research. Grossman et al. introduce ComPile, a large LLVM IR dataset extracted from production software written in languages that use the LLVM compilation infrastructure, including C/C++, Rust, Swift, and Julia. The dataset contains approximately 182 billion tokens of LLVM IR and is intended to support research into language models and machine-learned compiler components \cite{grossman2024dmlr-compile}. ComPile provides a large-scale resource for studying compiler representations and training models using intermediate rather than exclusively source-level code.

Recent work has also investigated correctness and verification when using language models to transform compiler representations. Fang et al. introduce LLM-VeriOpt, which incorporates feedback from the Alive2 formal verifier into reinforcement-learning training for an LLM-based LLVM IR peephole optimizer. The verifier's semantic-equivalence results provide feedback to the learning process, encouraging the model to generate transformations that are both useful and correct \cite{11395239}. Kwon et al. introduce a compiler-runtime cooperative Chain of Verification framework for LLM-based code optimization. Their approach combines static checks, symbolic equivalence verification, and runtime verification to increase the coverage of LLM-generated transformations while maintaining correctness \cite{11395240}. These approaches focus on generating or validating code transformations rather than predicting whether an existing compiler transformation should be performed.

\subsection{Compiler Infrastructure and Program Representations}

The LLVM and MLIR compiler infrastructures provide the foundation for intermediate representations and transformations used in modern compiler research. Lattner and Adve introduce LLVM as a compiler framework based on a language-independent, static single assignment representation that supports program analysis and transformation across multiple compilation stages \cite{1281665}. Building on this style of extensible compiler infrastructure, Lattner et al. introduce MLIR, a framework for representing programs at multiple levels of abstraction through extensible dialects and transformations. MLIR is designed to support reusable compiler components and facilitate the construction of domain-specific compilation pipelines \cite{mlir}.

The effectiveness of learned compiler policies also depends on how program information is represented. VenkataKeerthy et al. introduce IR2Vec, a framework for generating distributed vector representations of LLVM IR programs. By combining representation learning with program-flow information, IR2Vec captures structural and semantic characteristics of programs and provides embeddings that can be used as input to machine-learning models for compiler optimization tasks \cite{10.1145/3418463}. Sýkora et al. introduce GRANITE, a graph neural network model that estimates basic-block instruction throughput across different processor microarchitectures. GRANITE represents basic blocks as graphs containing instruction-level structural and data dependencies, demonstrating the use of graph-based representations for predicting hardware-related properties of compiled code \cite{9975403}.

Finally, Leppänen et al. present a composable open-source toolchain for synthesizing hardware accelerators from OpenCL command buffers. Their work demonstrates an extensible compilation pipeline for FPGA acceleration that integrates high-level programming abstractions with hardware synthesis and uses MLIR as part of its compiler infrastructure \cite{10.1145/3786204}. This work provides an additional example of MLIR's application in extensible and domain-specific compilation systems.

\section{Methodology}
\label{sec:methodology}

\subsection{Inlining as a Graph-Structured Decision Problem}
\label{sec:graph-formulation}

Inlining is commonly represented as a binary decision: given a call site, determine whether the callee should be inlined into the caller. However, inlining decisions are not independent. Each transformation modifies the program's call graph, potentially changing the set of available functions, the relationships between functions, and the decisions that can be made at subsequent call sites. Consequently, this work formulates compiler inlining as a sequential decision-making problem over a dynamically changing directed graph.

For a given compilation module, let the call graph at decision step $t$ be represented by
\begin{equation}
    G_t = (V_t, E_t),
\end{equation}
where $V_t$ represents the set of callable functions and $E_t$ represents the set of call relationships between them. Each directed edge $e=(u,v)$ represents a call site originating in caller $u$ and targeting callee $v$. Multiple call sites between the same pair of functions are represented as distinct edges. Nodes and edges may additionally carry attributes describing function properties, call-site characteristics, and relevant compiler analysis information.

The graph is dynamic because an inlining transformation changes its topology. Given a call edge $e_t=(u,v)$, an inlining decision replaces the call operation in $u$ with the body of $v$. The call edge is removed, and calls contained within the inlined body become call relationships originating from $u$. Depending on the remaining uses of $v$ and whether the callee is discardable, the original function node may also be removed. Conversely, when the call is not inlined, the existing call relationship remains unchanged.

The transformation can therefore be expressed as
\begin{equation}
    G_{t+1} =
    \begin{cases}
        \mathcal{T}(G_t,e_t), & a_t = 1,\\
        G_t, & a_t = 0,
    \end{cases}
\end{equation}
where $a_t \in \{0,1\}$ denotes the decision to inline or retain the call, respectively, and $\mathcal{T}$ denotes the graph transformation induced by inlining.

This formulation captures an important property of the optimization problem: an individual decision affects the context in which subsequent decisions are evaluated. Inlining a function can introduce additional calls into its caller, eliminate an existing call edge, remove an otherwise unused function, or change the strongly connected components (SCCs) of the call graph. Therefore, two identical-looking call sites can have different optimization consequences depending on the state of the surrounding graph and the decisions made earlier in the compilation process.

The objective is to learn an inlining policy that selects decisions across the evolving graph while minimizing the size of the resulting compiled program. Formally, the policy is represented by
\begin{equation}
    \pi_{\theta}(a_t \mid s_t),
\end{equation}
where $\theta$ denotes the learned model parameters and $s_t$ represents the compiler state associated with the current call site and call graph.

\subsection{Graph Construction and Feature Extraction}
\label{sec:graph-features}

The compiler constructs and maintains the call graph during inlining. In the MLIR implementation, this functionality is built around MLIR's \texttt{CallGraph}, \texttt{CallGraphNode}, and \texttt{Inliner::ResolvedCall} abstractions. A resolved call identifies the call operation together with its source and target call-graph nodes, providing the information necessary to associate an inlining decision with its corresponding graph edge.

The model receives a feature representation derived from both the local call site and the surrounding graph. Rather than treating each call as an isolated example, the feature representation incorporates information about the caller, callee, and the current graph state.

The extracted features can be divided into three broad categories:

\begin{enumerate}
    \item \textit{Call-site features:} Characteristics of the individual call operation, including the number of arguments, constant arguments, call-site cost, and call-site position or height within the inlining process.

    \item \textit{Function-level features:} Properties of the caller and callee, including basic block counts, instruction counts, loop depth, conditionally executed blocks, function users, and the number of direct calls to defined functions.

    \item \textit{Graph-level features:} Properties describing the current call graph, including the number of nodes, number of edges, call-graph connectivity, and the position of functions within the SCC processing order.
\end{enumerate}

These features are assembled into a tensor representation consumed by the MLGO model runner. In particular, graph-level features such as node count and edge count provide information about the current size and connectivity of the compilation graph. Function-level properties provide additional information about the structural consequences of inlining individual nodes, while call-site features characterize the specific edge being considered.

The implementation also maintains function-property information (FPI) for callable functions. This information includes properties such as total instruction count, direct calls to defined functions, and maximum loop depth. FPI data is cached to avoid repeatedly traversing function regions and is invalidated or recomputed when transformations change the corresponding function bodies.

Strongly connected components are particularly important because recursive call relationships introduce dependencies that cannot be adequately represented by examining individual functions in isolation. The inliner processes the call graph through SCC-based traversal, during which components may split as calls are inlined or functions become unreachable. The ML inline advisor therefore maintains graph-accounting information across SCC entry and exit. It tracks previously observed nodes, changes in edge counts, newly discovered nodes, and nodes scheduled for deletion.

Because MLIR's call-graph representation does not expose all of the node-lifecycle information available in LLVM's lazy call graph, the implementation explicitly tracks nodes scheduled for deletion. This ensures that graph statistics are updated consistently when inlining causes functions to become dead or otherwise removable.

Importantly, the model does not need to receive the entire adjacency matrix of the call graph as its input. Instead, the compiler maintains the graph explicitly and provides graph-derived features to the model at each decision point. This allows the learned policy to use structural information while preserving the existing compiler's graph traversal and transformation machinery.

\subsection{MLGO Integration and Inlining Decisions}
\label{sec:mlgo-integration}

The MLIR implementation extends LLVM's MLGO inlining architecture through an MLIR-compatible inline advisor and inline advice abstraction. The \texttt{MLInlineAdvisor} is responsible for obtaining model recommendations, while \texttt{MLInlineAdvice} represents the recommendation associated with an individual call site and records the eventual outcome of the inlining attempt.

For each eligible call site, the advisor obtains the current graph and function features, constructs the model input tensors, and evaluates the learned policy. The resulting model output represents a binary recommendation:
\begin{equation}
    a_t =
    \begin{cases}
        1, & \text{inline the call},\\
        0, & \text{retain the call}.
    \end{cases}
\end{equation}

The implementation supports both inference and development workflows. In inference mode, the model directly supplies the inlining recommendation. In development mode, the infrastructure can execute a model under training, record observations and decisions, and associate the resulting compilation behavior with a reward signal. The default inliner recommendation can also be recorded alongside the learned recommendation, allowing the behavior of different policies to be compared.

Several compiler constraints are maintained independently of the learned policy. Mandatory inlining requirements, such as functions marked for mandatory inlining, take precedence over model recommendations. These decisions are not treated as ordinary learning examples because the policy is not free to reject them. Additionally, configurable size-increase thresholds can prevent further discretionary inlining when the accumulated size growth exceeds a specified limit. A skip policy can also bypass machine learning decisions for callers that do not satisfy a specified coldness criterion.

The outcome of each attempted decision is recorded separately. Inlining can succeed while retaining the callee, succeed while scheduling the callee for deletion, fail after being attempted, or remain unattempted because the advisor rejected the recommendation. Distinguishing these outcomes is necessary for accurate advisor bookkeeping and training-data collection. In particular, mandatory inlining operations are excluded from ordinary training observations.

\subsection{Training Corpus Generation}
\label{sec:corpus}

The training and evaluation methodology uses three large software codebases: Fuchsia, LLVM, and Chromium. These projects provide different distributions of source code, function structures, call-graph topologies, and compilation workloads, allowing the learned policies to be evaluated beyond a single application domain.

Fuchsia is used as an initial large-scale training environment. Its build system provides the compilation information necessary to identify individual translation units and their associated compiler configurations. The build outputs and embedded LLVM bitcode are used to construct a corpus of compilation modules suitable for MLGO trace generation and policy training.

The general corpus-generation process consists of the following stages:

\begin{enumerate}
    \item Extract the compilation commands and relevant build configuration for each target module.
    \item Obtain the corresponding compiler intermediate representation and identify eligible call sites.
    \item Run the default inlining policy to collect baseline inlining decisions and associated feature observations.
    \item Execute alternative policies to collect additional decision trajectories and resulting binary-size measurements.
    \item Associate each module's decision traces with its resulting compilation metrics.
\end{enumerate}

The same general procedure is applied to LLVM and Chromium. Their compilation modules are processed to generate call-site observations and inlining traces using consistent feature definitions and model interfaces. This permits evaluation of policies trained within a particular codebase as well as investigation of their transferability to other software projects.

To avoid overly optimistic evaluation, training and testing data should be separated at the module level. Where cross-project generalization is evaluated, the training and evaluation codebases should also remain distinct.

\subsubsection{Proximal Policy Optimization}
\label{sec:ppo-training}

Proximal Policy Optimization (PPO) is used to train the inlining policy through reinforcement learning. Unlike supervised learning approaches that reproduce decisions made by an existing inlining heuristic, PPO optimizes the policy according to the resulting compilation outcomes. Inlining is modeled as a sequential decision-making process over a dynamically changing call graph, where each decision can alter the graph structure and consequently affect subsequent decisions.

Let the call graph at decision step $t$ be represented by $G_t=(V_t,E_t)$, where $V_t$ is the set of callable functions and $E_t$ is the set of call-site relationships between them. The state $s_t$ consists of the current graph and the call site being considered. The policy $\pi_\theta(a_t \mid s_t)$ selects an action $a_t \in \{0,1\}$, indicating whether the current call should be inlined. A successful inlining operation transforms the call graph by removing the original call edge, introducing call relationships associated with the inlined function body, and potentially removing the callee node if it is no longer required. Therefore, the state observed at the next decision depends on the preceding inlining actions.

A compilation trajectory is a sequence of states and decisions generated while processing a module:
\begin{equation}
    \tau =
    \left(
        s_0,a_0,s_1,a_1,\ldots,s_T,a_T
    \right).
\end{equation}

The policy parameters $\theta$ are optimized iteratively using trajectories collected by compiling modules with the current policy. The high-level training procedure is shown in Algorithm~\ref{alg:ppo-training}, as described in \cite{Trofin2021}.

\begin{algorithm}
\caption{PPO Training for Inlining}
\label{alg:ppo-training}
\begin{algorithmic}[1]
    \State Initialize policy parameters $\theta$
    \For{iteration $=1,2,\ldots$}
        \State Compile using policy $\pi_\theta$ to collect $n$ trajectories
        \State Evaluate the resulting native code sizes and compute trajectory rewards
        \State Compute baseline-adjusted rewards for the collected trajectories
        \State Update $\theta$ using the PPO objective
    \EndFor
\end{algorithmic}
\end{algorithm}

The policy gradient is based on the probability of selecting the observed inlining actions. A direct policy-gradient formulation is:
\begin{equation}
\label{equation: pg}
    \nabla_{\theta}J(\theta)
    =
    \mathbb{E}
    \left[
        \sum_{t=0}^{T}
        R \nabla_{\theta}
        \log \pi_{\theta}(a_t \mid s_t)
    \right],
\end{equation}
where $R$ is the total reward obtained from the compilation trajectory.

One of the central improvements used in PPO is the introduction of a baseline $B$ to reduce the variance of policy-gradient estimates. Subtracting this baseline produces the baseline-adjusted gradient:
\begin{equation}
\label{equation: ppo_gradient}
    \nabla_{\theta}J(\theta)
    =
    \mathbb{E}
    \left[
        \sum_{t=0}^{T}
        (R-B)
        \nabla_{\theta}
        \log \pi_{\theta}(a_t \mid s_t)
    \right].
\end{equation}

The quantity $R-B$ measures the policy's performance relative to the baseline. Positive values indicate a result better than the baseline, while negative values indicate a comparatively worse outcome. This provides a more informative learning signal than using the total reward directly.

In conventional PPO formulations, the total reward can be replaced with the return following each action,
\begin{equation}
    G_t = \sum_{t'=t}^{T} r_{t'},
\end{equation}
where $r_{t'}$ is the reward associated with an individual decision. In that setting, the baseline is commonly represented by a value function $V(s_t)$ that estimates the expected future return from the current state.

However, the inlining-for-size problem presents two difficulties with this formulation. First, it is difficult to assign an accurate native-code-size reward to an individual inlining decision because native code generation occurs after the inlining pass. Second, the reduced state representation used by the policy does not retain sufficient information to reliably predict the remaining compilation reward. Consequently, this work uses the total module-level reward rather than approximating partial returns with a learned value function.

The total reward is obtained by measuring the generated native code size after compilation. Let $S_{\mathrm{ref}}$ denote the reference native code size and $S_{\pi}$ denote the size produced by the learned policy. The size-reduction reward is:
\begin{equation}
\label{equation: size-reward}
    R = S_{\mathrm{ref}} - S_{\pi}.
\end{equation}

The baseline $B$ represents the corresponding size-reduction reward obtained using the default heuristic inlining policy. Thus, $R-B$ measures the learned policy's improvement or degradation relative to the heuristic baseline. This approach provides a directly measurable reward without requiring the compiler to estimate the native-code-size contribution of every individual call site.

\paragraph{Challenges and Implementation Details.}

Two primary challenges arise when applying PPO to compiler inlining: the complexity of the call-graph state space and the difficulty of obtaining an accurate reward for individual inlining decisions.

\textbf{Complex graph-structured state space.}
The full state of the inlining problem consists of the current call graph and the call site being considered. Explicitly encoding and processing the complete graph at every decision would introduce considerable computational and memory overhead into the compiler. Furthermore, the graph changes after successful inlining operations, requiring the representation to be updated throughout compilation.

To address this challenge, the full graph is maintained by the compiler, while the policy receives a reduced numerical representation derived from the graph and the current call site. The representation captures local properties of the caller and callee, characteristics of the call site, and global information about the call graph. The eleven structural features used in the reduced state representation are summarized in Table~\ref{table:feature-list}.

\begin{table}[t]
\centering
\small
\begin{tabular}{|l|l|}
\hline
\textbf{Category} & \textbf{Feature} \\
\hline
\multirow{3}{*}{Caller}
    & caller\_basic\_block\_count \\
    & caller\_conditionally\_executed\_blocks \\
    & caller\_users \\
\hline
\multirow{3}{*}{Callee}
    & callee\_basic\_block\_count \\
    & callee\_conditionally\_executed\_blocks \\
    & callee\_users \\
\hline
\multirow{3}{*}{Call site}
    & callsite\_height \\
    & cost\_estimate \\
    & number\_constant\_params \\
\hline
\multirow{2}{*}{Call graph}
    & edge\_count \\
    & node\_count \\
\hline
\end{tabular}
\caption{Reduced feature representation for inlining-for-size.}
\label{table:feature-list}
\end{table}

The caller and callee features describe the local structural properties of the two functions connected by the current call edge. Call-site features characterize the individual inlining opportunity, while the graph-level features provide a limited representation of the surrounding program structure. In particular, the node and edge counts provide information about the current size and connectivity of the call graph as it evolves during compilation.

This representation avoids requiring a graph neural network or an explicit adjacency-matrix input while retaining information about both the local inlining opportunity and the global compilation state. It also limits the additional computational and memory requirements imposed on the compiler. More elaborate graph-embedding techniques could provide a richer representation, but are not required by the current implementation.

The reduced state necessarily discards some information about the complete call graph. Nevertheless, it retains structural information related to the current inlining heuristic, including caller and callee properties, call-site characteristics, and graph-wide statistics. The compiler continues to maintain the complete graph independently of the policy representation, ensuring that transformations and subsequent decisions operate on the actual program structure rather than an approximate graph.

\textbf{Impractical per-decision reward definition.}
A second challenge is obtaining the native code size attributable to an individual inlining decision. Native code generation occurs in later compilation stages, after the inlining pass has completed. Moreover, the final native representation of a function can change as additional call sites are inlined. Consequently, measuring the isolated size contribution of an individual call edge is not straightforward.

Instead, the training process assigns a total reward to the complete compilation trajectory. After the compiler finishes processing a module, the resulting native code size is measured and compared with the reference policy's output. The resulting size reduction is used as the reward for the trajectory, and the baseline-adjusted reward is associated with the decisions collected throughout that compilation.

Using total trajectory rewards simplifies the reward-collection process and avoids requiring intermediate native-code-size estimates. However, it also has limitations. Every decision in a trajectory receives the same module-level reward signal, even though individual decisions may have different effects on the final program size. As a result, more trajectories may be required to obtain sufficiently informative training data, and the final policy may be less effective than one trained using accurate per-decision rewards.

\textbf{PPO policy updates.}
PPO uses a constrained policy-update objective to prevent excessively large changes between successive policy iterations. For a collected action, define the probability ratio:
\begin{equation}
    r_t(\theta) =
    \frac{
        \pi_{\theta}(a_t \mid s_t)
    }{
        \pi_{\theta_{\mathrm{old}}}(a_t \mid s_t)
    }.
\end{equation}

Using the baseline-adjusted reward as the trajectory-level advantage, the clipped PPO objective is:
\begin{equation}
\label{equation: ppo-clipped}
    L^{\mathrm{CLIP}}(\theta)
    =
    \mathbb{E}_t
    \left[
        \min
        \left(
            r_t(\theta)(R-B),
            \operatorname{clip}
            \left(
                r_t(\theta),1-\epsilon,1+\epsilon
            \right)(R-B)
        \right)
    \right],
\end{equation}
where $\epsilon$ controls the permitted change in the policy probability ratio. The PPO training implementation additionally incorporates the appropriate optimization terms used by its training procedure, as described in~\cite{Trofin2021}.

The use of a module-level reward and a reduced graph-derived state representation allows PPO to optimize an inlining policy without requiring an explicit value network or an expensive full-graph representation at every decision. The resulting model learns from complete compilation trajectories, where each trajectory reflects the cumulative effects of a sequence of interdependent graph transformations.

\subsection{BC-MAX: Offline Imitation Learning}
\label{sec:bcmax}

In addition to PPO, this work investigates BC-MAX, a maximum-reward behavior-cloning approach for offline imitation learning. Whereas PPO directly optimizes a policy through reinforcement learning, BC-MAX learns from previously collected trajectories generated by multiple existing policies. Its central idea is to select the highest-reward baseline trajectory for each compilation context and train a new policy to imitate the decisions contained in the selected trajectories.

The motivation for this approach is that different inlining policies may perform differently across program modules. A policy that produces favorable object-size reductions for one module may perform poorly on another due to differences in function structure, call-graph connectivity, and available inlining opportunities. Rather than selecting one baseline policy as the universal training target, BC-MAX constructs a training dataset by selecting the best-performing policy independently for each module.

\paragraph{Algorithm.}

Let $\mathcal{B}=\{\pi_i\}_{i\in[K]}$ denote a collection of $K$ baseline policies, which may include the default compiler heuristic, PPO-trained policies, and other previously evaluated inlining policies. Let $D_1$ represent the distribution of compilation contexts, where each context $x_j$ corresponds to a compilation module and its associated initial program state.

For each context $x_j$, every baseline policy is executed to produce a complete compilation trajectory:
\begin{equation}
    \tau_{i,j}
    =
    \left(
        s_{j,0},a_{j,0},
        s_{j,1},a_{j,1},
        \ldots,
        s_{j,T}
    \right),
\end{equation}
where $s_{j,h}$ represents the compiler state at decision step $h$ and $a_{j,h}$ denotes the corresponding inlining decision. Each trajectory captures the sequence of transformations performed by a particular baseline while processing the module.

The reward associated with a trajectory is denoted by $\mathcal{R}(\tau_{i,j})$. For each compilation context, the baseline producing the highest cumulative reward is selected:
\begin{equation}
\label{eq:bcmax-selection}
    i_j =
    \underset{i\in[K]}{\operatorname{argmax}}
    \ \mathcal{R}(\tau_{i,j}).
\end{equation}

The selected trajectory is therefore the best-performing trajectory among the available baselines for that particular module:
\begin{equation}
    \tau_j^* = \tau_{i_j,j}.
\end{equation}

After selecting the highest-reward trajectory for each context, the resulting trajectories are combined into an offline supervised-learning dataset:
\begin{equation}
\label{eq:bcmax-dataset}
    \mathcal{D}_{\mathrm{BC}}
    =
    \bigcup_{j=1}^{n}
    \left\{
        (s_{j,h},a_{j,h})
        \mid
        (s_{j,h},a_{j,h})\in\tau_j^*
    \right\}.
\end{equation}

The objective is to find a policy $\hat{\pi}\in\Pi$ that imitates the decisions of the selected baselines. Conceptually, this can be expressed as minimizing the number of disagreements between the learned policy and the selected trajectories:
\begin{equation}
\label{eq:bcmax-objective}
    \hat{\pi}
    =
    \underset{\pi\in\Pi}{\operatorname{argmin}}
    \sum_{j=1}^{n}
    \sum_{(s_{j,h},a_{j,h})\in\tau_j^*}
    \mathbf{1}
    \left(
        \pi(s_{j,h})\neq a_{j,h}
    \right).
\end{equation}

In practice, the behavior-cloning objective can be optimized using the negative log-likelihood of the selected actions:
\begin{equation}
\label{eq:bcmax-loss}
    L_{\mathrm{BC}}(\theta)
    =
    -\mathbb{E}_{(s,a^*)\sim\mathcal{D}_{\mathrm{BC}}}
    \left[
        \log\pi_{\theta}(a^*\mid s)
    \right].
\end{equation}

The complete BC-MAX procedure is summarized in Algorithm~\ref{alg:bcmax}, as described in \cite{marinov2024}.

\begin{algorithm}[t]
\caption{BC-MAX: Behavior Cloning from the Best Per-Context Baseline}
\label{alg:bcmax}
\begin{algorithmic}[1]
    \Require Baseline policies $\{\pi_i\}_{i\in[K]}$, context distribution $D_1$, policy class $\Pi$
    \Ensure Learned policy $\hat{\pi}\in\Pi$

    \State Initialize dataset $\mathcal{D}_{\mathrm{BC}}=\emptyset$

    \For{$j=1,\ldots,n$}
        \State Sample compilation context $x_j\sim D_1$
        \State Collect trajectories $\{\tau_{i,j}\}_{i\in[K]}$ by executing each baseline policy $\pi_i$ on $x_j$
        \State Select best baseline:
        \[
            i_j =
            \operatorname*{arg\,max}_{i\in[K]}
            \mathcal{R}(\tau_{i,j})
        \]
        \State Add the state-action pairs from $\tau_{i_j,j}$ to $\mathcal{D}_{\mathrm{BC}}$
    \EndFor

    \State Train $\hat{\pi}$ by minimizing the behavior-cloning loss in Equation~\ref{eq:bcmax-loss}
    \State \Return $\hat{\pi}$
\end{algorithmic}
\end{algorithm}

\paragraph{Graph-Structured Trajectory Selection.}

An important consideration when applying BC-MAX to compiler inlining is that the training examples originate from graph-dependent trajectories. The state associated with a call site represents the call graph after all preceding inlining decisions within that trajectory. Since successful inlining can introduce new call edges, remove existing edges, and eliminate functions, different baseline policies can produce substantially different graph states even when processing the same initial module.

Consequently, BC-MAX preserves the association between each observation, its corresponding action, and the trajectory from which it originated. In particular, the algorithm selects an entire compilation trajectory for each module rather than independently selecting the best action for every call site across different baselines. This distinction is important because combining individual decisions from different trajectories could produce a sequence of actions that was never evaluated in a consistent compiler state.

The resulting policy learns to imitate complete sequences of graph-dependent decisions while receiving the benefit of multiple baseline policies. The selection process effectively constructs a dataset that combines the strengths of different policies across the compilation corpus without requiring a single baseline to perform consistently well on every module.

\paragraph{Iterative Policy Improvement.}

The BC-MAX procedure can be repeated iteratively. After training a new policy, it can be added to the existing collection of baseline policies. The expanded collection is then evaluated across the compilation contexts, and the highest-reward trajectory for each module is selected again. The resulting dataset is used to train the next policy.

This process can be expressed as:
\begin{equation}
    \mathcal{B}_{k+1}
    =
    \mathcal{B}_{k}
    \cup
    \{\hat{\pi}_{k}\},
\end{equation}
where $\hat{\pi}_{k}$ denotes the policy learned at iteration $k$. Each iteration expands the set of available trajectories from which the maximum-reward training dataset can be constructed.

Unlike PPO, which updates its policy through reward-driven optimization, BC-MAX performs supervised learning over trajectories collected from existing policies. Its effectiveness therefore depends on the diversity and quality of the available baseline policies, as well as the ability of the learned policy class to imitate decisions across different compilation contexts.

The initial corpus construction and baseline collection use Fuchsia for training, providing a large collection of real-world compilation modules. The same trajectory-selection and behavior-cloning methodology can subsequently be applied to LLVM and Chromium for testing. These additional codebases provide opportunities to investigate whether the selected policies generalize across different call-graph distributions and compiler workloads.

\subsection{Evaluation Across Software Codebases}
\label{sec:evaluation-method}

The PPO and BC-MAX policies are evaluated against the default compiler inlining heuristic using compiled program-size measurements. The primary objective is to determine whether machine-learning-guided inlining can reduce generated binary size while maintaining compilation correctness.

For a collection of $N$ evaluated modules, let $S_i^{\mathrm{default}}$ and $S_i^{\mathrm{ML}}$ denote the binary-size measurements obtained from the default and learned policies, respectively. The aggregate size reduction is calculated as
\begin{equation}
    \Delta_{\mathrm{aggregate}}
    =
    \frac{
        \sum_{i=1}^{N} S_i^{\mathrm{default}}
        -
        \sum_{i=1}^{N} S_i^{\mathrm{ML}}
    }{
        \sum_{i=1}^{N} S_i^{\mathrm{default}}
    }
    \times 100\%.
\end{equation}

Per-module reductions are also calculated:
\begin{equation}
    \Delta_i
    =
    \frac{
        S_i^{\mathrm{default}} - S_i^{\mathrm{ML}}
    }{
        S_i^{\mathrm{default}}
    }
    \times 100\%.
\end{equation}

Reporting both aggregate and per-module measurements is important because improvements on a small number of large modules can dominate aggregate results. Mean, median, and standard deviation of the per-module reductions provide additional information about the consistency of a learned policy.

The evaluation compares the default heuristic, PPO-trained policies, and BC-MAX policies. Experiments are conducted using Fuchsia (training), LLVM (testing), and Chromium (testing) to examine both within-project performance and cross-project generalization. Compilation success and correctness are treated as requirements rather than optional performance metrics.

In addition to final binary size, the training infrastructure records inlining decisions, graph-derived features, and policy outcomes. This provides information for investigating why a policy makes particular decisions and how those decisions affect subsequent graph states. It also supports comparisons between policies beyond their final size measurements.

Overall, the methodology treats inlining as graph-structured optimization in which each action changes the environment for subsequent decisions. PPO explores this sequential decision space through reward-driven policy updates, while BC-MAX learns from the highest-reward trajectories produced by multiple baselines. The MLIR implementation provides the graph-maintenance, feature-extraction, and model-integration infrastructure necessary to apply these approaches within a compiler.

\section{Results}
\label{sec:results}

\subsection{Evaluation on the LLVM Test Set}
\label{sec:llvm-results}

The evaluation examines the effectiveness of PPO-trained and BC-MAX imitation-learning inlining policies across both LLVM IR and MLIR compilation modules. Both approaches are evaluated against the default compiler inlining heuristic, using generated object-file size as the primary evaluation metric. The LLVM IR evaluation covers 8,176 modules, while the corresponding MLIR evaluations cover 472 modules for PPO and 474 modules for BC-MAX.

Table~\ref{tab:inlining-results} summarizes the object-size reductions obtained on the LLVM test set. For LLVM IR, PPO reduces the aggregate object size from 339.44 MB to 318.99 MB, corresponding to an absolute reduction of 20.45 MB, or 6.02\%. BC-MAX achieves a slightly larger reduction, decreasing the aggregate size to 317.96 MB, or 6.33\%. The per-module statistics show a similar trend, with BC-MAX achieving a mean reduction of 7.22\% and a median reduction of 6.30\%, compared to 6.77\% and 5.88\% for PPO, respectively. Both approaches improve the majority of evaluated modules: PPO improves 83.73\% of modules, while BC-MAX improves 84.74\%. These results suggest that both reinforcement learning and offline imitation learning can identify inlining decisions that improve upon the default heuristic, with BC-MAX exhibiting a modest improvement over PPO on this evaluation set.

\begin{table*}[t]
    \centering
    \caption{Object-size reduction from PPO and BC-MAX inlining policies across LLVM IR and MLIR on the LLVM test set.}
    \label{tab:inlining-results}
    \footnotesize
    \setlength{\tabcolsep}{8pt}
    \renewcommand{\arraystretch}{1.1}
    \begin{tabular*}{\textwidth}{@{\extracolsep{\fill}}lrrrr@{}}
        \toprule
        & \multicolumn{2}{c}{LLVM IR} & \multicolumn{2}{c}{MLIR} \\
        \cmidrule(lr){2-3} \cmidrule(lr){4-5}
        Metric & PPO & BC-MAX & PPO & BC-MAX \\
        \midrule
        \multicolumn{5}{l}{\textit{Aggregate results}} \\
        Modules                  & 8{,}176 & 8{,}176 & 472 & 474 \\
        Default size (MB)        & 339.44 & 339.44 & 184.03 & 197.56 \\
        Optimized size (MB)      & 318.99 & 317.96 & 15.24 & 15.71 \\
        Size reduction (MB)      & 20.45 & 21.48 & 168.79 & 181.86 \\
        Aggregate reduction (\%) & 6.02 & 6.33 & 91.72 & 92.05 \\
        \midrule
        \multicolumn{5}{l}{\textit{Per-module reduction}} \\
        Mean (\%)                & 6.77 & 7.22 & 62.43 & 62.57 \\
        Median (\%)              & 5.88 & 6.30 & 67.26 & 67.34 \\
        Std. deviation (\%)      & 9.12 & 9.15 & 29.67 & 29.69 \\
        25th percentile (\%)     & 1.73 & 2.20 & 50.29 & 50.51 \\
        75th percentile (\%)     & 9.92 & 10.53 & 87.27 & 87.31 \\
        \midrule
        \multicolumn{5}{l}{\textit{Module outcomes}} \\
        Improved                 & 6{,}846 (83.73\%) & 6{,}928 (84.74\%) & 419 (88.77\%) & 421 (88.82\%) \\
        Regressed                & 797 (9.75\%) & 685 (8.38\%) & 0 (0.00\%) & 0 (0.00\%) \\
        Unchanged                & 533 (6.52\%) & 563 (6.89\%) & 53 (11.23\%) & 53 (11.18\%) \\
        \bottomrule
    \end{tabular*}
\end{table*}
The MLIR results demonstrate substantially larger aggregate reductions. PPO reduces the aggregate object size from 184.03 MB to 15.24 MB, corresponding to a reduction of 168.79 MB, or 91.72\%. BC-MAX reduces the aggregate size from 197.56 MB to 15.71 MB, corresponding to a reduction of 181.86 MB, or 92.05\%. At the per-module level, the two approaches exhibit similar distributions, with mean reductions of 62.43\% and 62.57\%, respectively. Both approaches improve approximately 89\% of evaluated modules and report no regressions.

However, the MLIR evaluation covers substantially fewer modules than the LLVM IR evaluation. While the LLVM IR experiments include 8,176 modules, only 472 and 474 modules were successfully evaluated using PPO and BC-MAX, respectively. This reduction in sample coverage may be attributable to limitations or incomplete support in the C/C++-to-CIR translation process and subsequent dialect lowering stages. In particular, unsupported language constructs, incomplete dialect conversions, or translation failures may prevent portions of the original corpus from reaching the representation required for MLIR-based inlining. Consequently, the current MLIR results should be interpreted as an evaluation over the subset of modules successfully processed by the MLIR pipeline, rather than as a directly equivalent evaluation of the entire LLVM IR corpus.

The differing MLIR sample counts also warrant caution when comparing PPO and BC-MAX aggregate results. Their evaluations use different numbers of modules and have different default aggregate object sizes. Therefore, the small difference in aggregate reduction should not be interpreted as definitive evidence that one approach outperforms the other. Such an interpretation can be made with the LLVM-IR column data provided, to a certain degree. Nevertheless, similar statistics per-module indicate that both approaches achieve comparable reductions in their respective evaluated subsets.

An additional distinction between the aggregate and per-module statistics is important when interpreting these results. The aggregate reduction measures the overall change in object size across the evaluated corpus, whereas the per-module statistics give each module equal weight. Consequently, large aggregate reductions do not necessarily imply equally large improvements across individual modules. This distinction is particularly relevant when evaluating different compiler representations, where the number and distribution of successfully processed modules may vary considerably.

The observed improvements result from a sequence of interdependent inlining decisions rather than independent predictions. Each successful inlining transformation modifies the program's call graph and can introduce new call sites, remove existing edges, or eliminate functions that are no longer required. Consequently, earlier decisions influence the states encountered by subsequent decisions throughout compilation.

\subsection{Cross-Project Evaluation on Chromium}
\label{sec:chromium-results}

To investigate whether the learned inlining policies extend beyond the LLVM test corpus, additional evaluations were performed using Chromium. This experiment provides a substantially larger software corpus and an opportunity to examine the behavior of the learned policies across a different collection of compilation modules.

Table~\ref{tab:chromium-inlining-results} summarizes the Chromium results. For LLVM IR, both PPO and BC-MAX were evaluated on 42,383 modules. PPO reduces the aggregate object size from 502.63 MB to 399.46 MB, achieving an absolute reduction of 103.17 MB, or 20.53\%. BC-MAX reduces the aggregate size to 400.52 MB, corresponding to a reduction of 102.12 MB, or 20.32\%. The per-module statistics are also similar, with mean reductions of 9.39\% for PPO and 9.34\% for BC-MAX. PPO improves 68.91\% of modules, while BC-MAX improves 69.06\%. These results indicate that both approaches retain their ability to improve object size when evaluated on a substantially larger and different software corpus.
\begin{table*}[t]
    \centering
    \caption{Object-size reduction from PPO and BC-MAX inlining policies across LLVM IR and MLIR on the Chromium test set.}
    \label{tab:chromium-inlining-results}
    \footnotesize
    \setlength{\tabcolsep}{8pt}
    \renewcommand{\arraystretch}{1.1}
    \begin{tabular*}{\textwidth}{@{\extracolsep{\fill}}lrrrr@{}}
        \toprule
        & \multicolumn{2}{c}{LLVM IR} & \multicolumn{2}{c}{MLIR} \\
        \cmidrule(lr){2-3} \cmidrule(lr){4-5}
        Metric & PPO & BC-MAX & PPO & BC-MAX \\
        \midrule
        \multicolumn{5}{l}{\textit{Aggregate results}} \\
        Modules                  & 42{,}383 & 42{,}383 & 69 & 69 \\
        Default size (MB)        & 502.63 & 502.63 & 0.849 & 0.849 \\
        Optimized size (MB)      & 399.46 & 400.52 & 0.454 & 0.454 \\
        Size reduction (MB)      & 103.17 & 102.12 & 0.395 & 0.395 \\
        Aggregate reduction (\%) & 20.53 & 20.32 & 46.51 & 46.51 \\
        \midrule
        \multicolumn{5}{l}{\textit{Per-module reduction}} \\
        Mean (\%)                & 9.39 & 9.34 & 5.66 & 5.66 \\
        Median (\%)              & 6.72 & 6.74 & 0.00 & 0.00 \\
        Std. deviation (\%)      & 18.43 & 18.62 & 15.25 & 15.25 \\
        25th percentile (\%)     & 0.00 & 0.00 & 0.00 & 0.00 \\
        75th percentile (\%)     & 18.29 & 18.17 & 0.00 & 0.00 \\
        \midrule
        \multicolumn{5}{l}{\textit{Module outcomes}} \\
        Improved                 & 29{,}206 (68.91\%) & 29{,}268 (69.06\%) & 13 (18.84\%) & 13 (18.84\%) \\
        Regressed                & 6{,}448 (15.21\%) & 6{,}356 (15.00\%) & 1 (1.45\%) & 1 (1.45\%) \\
        Unchanged                & 6{,}729 (15.88\%) & 6{,}759 (15.95\%) & 55 (79.71\%) & 55 (79.71\%) \\
        \bottomrule
    \end{tabular*}
\end{table*}
The Chromium MLIR evaluation, however, covers only 69 modules, compared to 42,383 modules for LLVM IR. Both PPO and BC-MAX report an aggregate reduction of 46.51\%, decreasing the default object size from 848,800 bytes to 454,005 bytes. Although this represents a considerable aggregate reduction, the per-module statistics provide a more nuanced picture. The mean reduction is 5.66\%, while the median, 25th percentile, and 75th percentile are all 0.00\%. Of the 69 evaluated modules, 13 (18.84\%) improve, one (1.45\%) regresses, and 55 (79.71\%) remain unchanged.

The difference between the aggregate and per-module results suggests that the overall object-size reduction is concentrated in a relatively small number of modules, potentially those contributing disproportionately to the total object size. Thus, the aggregate reduction should not be interpreted as evidence that the MLIR policy consistently improves most Chromium modules. Instead, the per-module distribution indicates that the majority of evaluated modules exhibit no size change.

Similar to the LLVM test set, the substantially smaller MLIR sample is potentially attributable to incomplete dialect translation and lowering support in the C/C++-to-MLIR compilation pipeline. The reduction from 42,383 LLVM IR modules to only 69 MLIR modules highlights the practical challenges of applying MLIR-based optimization to a large, existing C/C++ codebase. In particular, the translation pipeline must successfully represent and lower a sufficiently broad range of language features and compiler constructs before the resulting modules can be used for training and evaluation. Further investigation of translation failures and unsupported dialect operations is necessary to determine the precise sources of this reduced coverage.

Notably, the reported Chromium MLIR results for PPO and BC-MAX are identical across all aggregate, per-module, and module-outcome statistics. This should be interpreted cautiously until the independent model configurations and evaluation outputs have been verified. The identical results alone do not establish that the two learning approaches behave equivalently.

Overall, the Chromium experiments provide evidence that learned inlining policies can reduce aggregate object size beyond the LLVM test corpus. However, the substantial difference in MLIR sample coverage limits the extent to which the current LLVM IR and MLIR results can be compared directly. Improving the reliability and coverage of the C/C++-to-MLIR translation pipeline will be important for establishing more comprehensive comparisons and evaluating the generalization of learned inlining policies across compiler representations and software projects.

\section{Lessons Learned}
One of the primary challenges encountered during this work was the additional complexity of integrating machine-learning-guided inlining into the C/C++ to MLIR compilation pipeline. Unlike the traditional LLVM compilation path, which benefits from a mature and well-established lowering process from Clang to LLVM IR, the MLIR-based approach introduces additional translation and compatibility considerations. In particular, translating C/C++ source code through ClangIR (CIR), lowering the resulting representation into MLIR dialects, and eventually converting it into LLVM IR requires coordinating multiple stages of an evolving compilation infrastructure. These additional stages introduce opportunities for incompatibilities, incomplete feature support, and differences in compiler behavior that are less prevalent in the traditional pipeline. However, the ongoing and active development of CIR is intended to address many of these gaps by bringing a more direct, MLIR-native representation of C and C++ into the Clang frontend. As CIR continues to mature, improvements in language coverage, lowering capabilities, and integration with existing MLIR infrastructure should make this compilation path increasingly practical for compiler optimization research.
\section{Conclusion}
\label{sec:conclusion}

This work investigates machine-learning-guided compiler inlining as a graph-structured optimization problem. The use of graph-derived features, including caller and callee properties, call-site characteristics, and global call-graph statistics, provide learned policies with information about the evolving compilation state. By investigating both reinforcement learning through PPO and offline imitation learning through BC-MAX, this work examines complementary approaches to learning inlining decisions.

A substantial component of this work involves extending LLVM's MLGO inlining infrastructure to MLIR. The implementation introduces MLIR-compatible inlining advisors and advice objects, integrates model inference and training workflows, and maintains the graph and function-property information required to account for transformations throughout SCC-based inlining. Additional functionality supports model execution, training-data collection, inlining outcome tracking, configurable profitability constraints, and optimization remarks. These additions provide infrastructure for investigating learned inlining policies across both LLVM IR and MLIR compilation environments.

The experimental results demonstrate that both PPO and BC-MAX can improve object-size reductions over the default inlining heuristic. On the LLVM test set, PPO and BC-MAX achieve aggregate reductions of 6.02\% and 6.33\%, respectively, across 8,176 LLVM IR modules. The corresponding MLIR evaluations achieve substantially larger aggregate reductions of 91.72\% and 92.05\%, although these results cover only 472 and 474 modules, respectively. Additional evaluations on Chromium demonstrate that the learned policies retain their effectiveness on a different and substantially larger software corpus. Across 42,383 LLVM IR modules, PPO achieves an aggregate reduction of 20.53\%, while BC-MAX achieves 20.32\%. The Chromium MLIR evaluation reports a 46.51\% aggregate reduction across 69 modules for both approaches.

Despite these encouraging results, the experiments reveal important limitations in the current MLIR compilation pipeline. The substantial reduction in the number of successfully evaluated MLIR modules compared with LLVM IR suggests that the C/C++ to CIR translation and subsequent dialect lowering stages remain significant obstacles to broader evaluation. Unsupported language constructs, incomplete dialect conversions, and translation failures may prevent portions of large software projects from reaching the representation required for MLIR-based optimization. The ongoing development of ClangIR (CIR) is particularly relevant to addressing these limitations, as improvements in its language coverage and integration with MLIR should facilitate more comprehensive evaluations. 

Ultimately, the objective is to develop a framework which can improve the inlining-for-size optimization capability of the MLIR optimizer. By combining graph-aware compiler state representations with reinforcement learning and offline imitation learning, this work provides a foundation for investigating learned inlining policies across different compiler representations or MLIR dialects. Further improvements to CIR integration, expanded MLIR evaluation coverage, and more systematic investigations of training-data requirements will be important steps toward determining the generality and practical applicability of learned compiler optimization policies for MLIR.
\section{Future Directions}
\label{sec:future-directions}
Several directions remain for improving the proposed ML-guided inlining framework. One area of interest is incorporating MLIR2Vec to provide richer representations of MLIR programs. The current implementation relies primarily on manually selected numerical features describing call sites, functions, and call-graph structure. Although this representation is computationally inexpensive, it captures only a limited portion of the semantic and structural information available in the intermediate representation. MLIR2Vec-style embeddings could provide learned representations of operations, regions, and surrounding program context, allowing the policy to consider information that is difficult to express through manually constructed features. Combining these embeddings with the existing graph-derived features may provide a more expressive representation of the evolving inlining state without requiring the policy to process the complete call graph directly.

Another direction is improving the MLIR inlining cost heuristic. The current cost estimation relies on relatively simple structural information, such as operation counts and the size relationship between callers and callees. This does not fully account for the potential simplification of a function after inlining, including constant propagation, dead operation elimination, control-flow simplification, and opportunities for subsequent optimizations. A more accurate cost model could incorporate operation-specific costs, dialect-specific information, and estimates of simplifications resulting from the substitution of call arguments. Additionally, evaluating cost estimates against actual generated object-code sizes could help calibrate the heuristic and improve the quality of the \texttt{cost\_estimate} feature supplied to the learned policy.

\begin{acks}
This material is based upon work supported by the U.S. Department of Energy, Office of Science, Office of Advanced Scientific Computing Research under prime contract DE-ACO5-000R22725 through the S4PST project funded by the Next Generation Scientific Software Technologies program. The University of Oregon’s Frankenstein Cluster was used for the experiments conducted herein.
\end{acks}

\bibliographystyle{ACM-Reference-Format}
\bibliography{references}

\end{document}